\documentclass[acmsmall,nonacm]{acmart}
\setcopyright{none}
\usepackage[babel]{csquotes}
\usepackage{array}
\usepackage{tabularx}
\usepackage{longtable}
\usepackage{multirow}
\usepackage{threeparttable}
\usepackage{colortbl}
\usepackage{subcaption}
\usepackage{float}

\usepackage{enumitem}
\usepackage{xspace}

\makeatletter
\g@addto@macro{\UrlBreaks}{\UrlOrds}
\makeatother

\AtBeginDocument{%
    \providecommand\BibTeX{{%
        \normalfont B\kern-0.5em{\scshape i\kern-0.25em b}
        \kern-0.8em\TeX}}}

\begin{document}

\title[Road Crossing and DHH Pedestrians]{Exploring Road Crossing Challenges and Accessible eHMI Concepts for Deaf and Hard-of-Hearing Pedestrians: A Multidisciplinary Focus Group Study}


\author{Wenge Xu}
\email{wenge.xu@bcu.ac.uk}
\orcid{0000-0001-7227-7437}
\affiliation{%
  \institution{Birmingham City University}
  \city{Birmingham}
  \country{United Kingdom}
}

\author{Foroogh Hajiseyedjavadi}
\email{foroogh.hajiseyedjavadi@bcu.ac.uk}
\orcid{0000-0003-3448-1239}
\affiliation{%
  \institution{Birmingham City University}
  \city{Birmingham}
  \country{United Kingdom}
}

\author{Mark Colley}
\email{m.colley@ucl.ac.uk}
\orcid{0000-0001-5207-5029}
\affiliation{%
  \institution{UCL Interaction Centre}
  \city{London}
  \country{United Kingdom}
}

\begin{abstract}
External human–machine interfaces (eHMIs) have been proposed to facilitate communication between automated vehicles (AVs) and pedestrians. However, limited research has explored their accessibility for d/Deaf and hard-of-hearing (DHH) pedestrians. We conducted a multidisciplinary focus group study with 12 participants, comprising six DHH people and six relevant stakeholders, to investigate existing road crossing challenges and the perceived accessibility of six visual eHMI concepts. Our findings highlight challenges associated with limited access to auditory information, visual attention demands, environmental conditions, and interactions with other road users. Participants identified user requirements for accessible eHMIs, including clear communication of vehicle states, public education, redundant communication cues, standardisation, and reliable operation across environmental conditions. We further identified perceived benefits, disadvantages, and concerns associated with each eHMI concept. These findings provide qualitative insights and design considerations for developing more accessible and inclusive AV–pedestrian communication. 
\end{abstract}




\maketitle

\section{Introduction and Related Work}
Communication between road users is essential for ensuring road safety~\citep{Färber2016}. Such communication is particularly important during pedestrian road crossing, where pedestrians rely on human drivers' behaviour, including eye contact, hand waves~\citep{10.1145/3409118.3475133}, smiles, and nods~\citep{SUCHA201741}, to inform their crossing decisions. However, these traditional vehicle--pedestrian communication cues may no longer be available with automated vehicles (AVs), as human drivers may engage in non-driving-related activities or may no longer be required~\citep{colley2022effects}. External human-machine interfaces (eHMIs) have been proposed to compensate for the absence of these traditional communication cues and facilitate communication between pedestrians and AVs.

Despite growing interest in eHMI design, much of the existing research has predominantly focused on nondisabled pedestrians, overlooking the accessibility needs of approximately 1.3 billion disabled people (16\% of the global population)\footnote{\href{https://www.who.int/news-room/fact-sheets/detail/disability-and-health}{WHO: Disability and Health}}. Without considering the diverse needs of disabled pedestrians, emerging AV communication technologies may introduce additional accessibility barriers and exacerbate existing transport inequalities. Although initial research has explored accessible eHMIs for people with vision impairments~\citep{Mark_Vision}, people with cognitive impairments~\citep{10.1145/3546717}, and wheelchair users~\citep{Asha_wheelchair}, relatively limited attention has been given to d/Deaf and hard-of-hearing (DHH) pedestrians. Globally, approximately 430 million people require rehabilitation to address disabling hearing loss, with this number projected to exceed 700 million by 2050\footnote{\href{https://www.who.int/news-room/fact-sheets/detail/deafness-and-hearing-loss}{WHO: Deafness and Hearing Loss}}.

\subsection{Road Crossing Challenges for d/Deaf and Hard-of-Hearing People}

Hearing and vision play important roles in perceiving and responding to surrounding traffic~\citep{deafblind}. \citet{SUCHA201741} investigated the factors influencing nondisabled pedestrians' crossing decisions, identifying vehicle speed, vehicle distance from the crossing, the presence of other pedestrians, traffic density, vehicles approaching from different directions, and drivers' communication cues (e.g., eye contact, hand gestures, and flashing headlights). These predominantly visual factors are also likely to be relevant to DHH pedestrians. Like other pedestrians, DHH people encounter visual challenges when crossing roads, including poor visibility, obstructed views caused by parked vehicles, low lighting, adverse weather conditions, and glare from surrounding light sources~\citep{wearther_lighting,crossing_visual}.

However, limited access to auditory information introduces additional road crossing challenges. Auditory cues can help pedestrians detect approaching vehicles before they become visible and understand the surrounding traffic environment. \citet{street_crossing_disability} highlighted the difficulties DHH pedestrians experience when crossing roads due to limited access to auditory stimuli. In particular, identifying the direction of approaching vehicles can be challenging for people with hearing loss~\citep{hearing_aids_can_fail,hearing_aid_location}. These challenges can contribute to reduced perceived safety~\citep{deaf_road_safety} and increased caution when interacting with other road users~\citep{street_crossing_disability}.

Hearing aids are commonly used assistive technologies among DHH people. Although hearing aids may improve sound localisation for some binaural users, their benefits are not consistent across users and devices, and in some cases, hearing aids may impair sound localisation~\citep{hearing_aids_can_fail}. Furthermore, hearing aids may not always be available due to factors such as affordability, battery depletion, or personal circumstances. Consequently, accessible road crossing communication should not rely exclusively on auditory information or assume that DHH pedestrians have access to hearing devices.

Understanding these existing road crossing challenges is important for informing the design of accessible AV--pedestrian communication. While AVs may introduce new opportunities to support DHH pedestrians through explicit communication, emerging communication technologies should account for existing sensory, environmental, infrastructural, and social challenges rather than introduce additional accessibility barriers.

\subsection{External Human-Machine Interfaces for Automated Vehicles}

Existing AV--pedestrian communication concepts have explored different locations for presenting information, including interfaces integrated into AVs, street infrastructure~\citep{street_infra}, and personal devices such as smartphones~\citep{smartphone} and augmented reality headsets~\citep{AR_eHMI}. While infrastructure-based and personal device-based communication may provide additional opportunities to support accessibility, these solutions may not always be available to pedestrians. For example, not all roads are equipped with appropriate communication infrastructure, and pedestrians may not carry compatible personal devices or have sufficient battery power. Therefore, this work focuses on vehicle-based eHMIs that communicate information directly to pedestrians without requiring additional infrastructure or personal devices.

\subsubsection{Visual eHMIs}

The visual modality is the most frequently investigated modality for conveying information to other road users~\citep{DEY_Taming}. Various visual eHMI concepts have been explored, ranging from futuristic implementations, such as shape-shifting vehicle hoods~\citep{Dey_interface}, to concepts that can be implemented using existing technologies, such as LED light strips~\citep{FAAS2020171} and road-based projections~\citep{CBurns_ehmi}.

These concepts have been designed to communicate different types of information, including the status of the AV (e.g., automation mode or driving speed)~\citep{symbol}, its intention (e.g., ``I am about to yield'')~\citep{street_infra}, its awareness of pedestrians (e.g., ``I see you'')~\citep{street_infra}, or instructions to pedestrians (e.g., ``Cross'')~\citep{smartphone}.

\citet{DEY_Taming} categorised existing visual eHMI concepts into nine design patterns: 
(1) Road-based Projection, which presents information on the road surface~\citep{CBurns_ehmi}; 
(2) Symbols, which employ graphical representations such as commonly recognised traffic signs~\citep{symbol}; 
(3) Text, which communicates information through written characters or numbers; 
(4) Smile, which employs anthropomorphic smiling expressions to communicate yielding intentions\footnote{\href{https://www.semcon.com/article/the-smiling-car}{Semcon: The Smiling Car}}; 
(5) Eyes, which communicate the AV's awareness of pedestrians~\citep{Eyes}; 
(6) Other Anthropomorphic Designs, including gestures, avatars, and other representations of human communication behaviour~\citep{smartphone}; 
(7) Abstract Lighting using one-dimensional displays, such as light bars or segments~\citep{Bumber_Light}; 
(8) Abstract Lighting using two-dimensional displays; and 
(9) Abstract Lighting using tracker-based displays to communicate the AV's situational awareness~\citep{DEY_Taming}.

Previous research has compared the effectiveness and perceived usability of these visual eHMI concepts. \citet{Dey_scalable} compared Situational Awareness, Progress Bar, Moving Light Bar, and Road-based Projection in scenarios involving multiple pedestrians, finding that Road-based Projection was preferred. Similarly, \citet{scalability_Mark} identified Road-based Projection as one of the better-performing concepts, while Progress Bar and Bumper Light performed better than Situational Awareness.

Other studies have investigated the presentation and content of visual eHMIs. \citet{ACKERMANN2019272} examined the effects of display location (windscreen, radiator grille, and road surface), message encoding (symbols and text), message content (vehicle status and pedestrian advice), and display technology (projection, display, and LED strips), finding that large text displays presenting advice on the windscreen were preferred. Text-based eHMIs have also been preferred over symbol-based interfaces in previous research~\citep{text_icons}. Furthermore, a field study conducted by \citet{WANG202110_text} suggested that easily understood interfaces, including text and vehicle speed displays, could improve pedestrians' perceived safety when interacting with AVs.

Research has also investigated the presentation of light-based eHMIs. \citet{Light_presentation} found that uniformly flashing or pulsing light animations were preferred over sideways-moving animations. \citet{visual_colour} demonstrated that a green--red traffic light metaphor could improve certain aspects of AV--pedestrian interaction. However, colour-based communication may introduce ambiguity regarding whether a signal represents the AV's behaviour or an instruction to the pedestrian, particularly for users unfamiliar with eHMIs.

Although these studies provide valuable insights into visual eHMI design, the applicability of their findings to DHH pedestrians warrants further investigation. Visual eHMIs may appear particularly suitable for DHH pedestrians because they do not require access to auditory information. However, presenting information visually does not necessarily ensure accessible communication. Additional visual cues may compete with the visual attention required to monitor surrounding traffic, while their accessibility may also depend on environmental visibility, message interpretability, and individual sensory and communication needs.

\subsubsection{Auditory eHMIs}

The auditory modality is the second most frequently investigated modality for conveying information to other road users~\citep{DEY_Taming}. Existing auditory eHMI concepts can broadly be categorised into verbal messages (speech)~\citep{Mahadevan_audio,DEB2018135,Hudson_verbal,multi_modal_dey} and non-speech auditory signals~\citep{Bell_sound,multi_modal_dey,Florentine}.

Previous studies have suggested that verbal messages may be preferred over non-speech auditory signals. For instance, \citet{DEB2018135} investigated different auditory communication methods through a virtual reality-based pedestrian crossing experiment, finding that verbal messages were preferred over beeping sounds, music, and the absence of auditory communication. Similarly, \citet{Hudson_verbal} reported a preference for verbal messages over music.

Comparisons between auditory and visual communication have also highlighted the importance of visual information in AV--pedestrian interaction. \citet{Florentine} found that auditory notifications could increase pedestrian engagement, although participants tended to prefer visual communication for understanding vehicle intentions. Similarly, \citet{DEB2018135} reported that visual eHMIs had a greater influence on participants' willingness to initiate crossing than the auditory concepts investigated in their study.

Although auditory communication may provide complementary information for some DHH pedestrians, its accessibility depends on individual hearing characteristics, access to hearing devices, and environmental conditions. Accordingly, the present study focuses on visual eHMIs to investigate how AVs could communicate with DHH pedestrians without requiring access to auditory information. This focus does not exclude the potential benefits of auditory or other sensory modalities as part of a broader multimodal communication approach.

\subsection{Research Gap and Contributions}

Despite extensive research on AV--pedestrian communication, relatively limited attention has been given to understanding how existing road crossing challenges experienced by DHH pedestrians should inform the design of accessible eHMIs. Furthermore, although visual eHMIs have been widely investigated, it remains important to understand their perceived benefits, limitations, and accessibility barriers from the perspectives of DHH people and relevant stakeholders.

To address these gaps, we conducted a multidisciplinary focus group study with twelve participants, comprising six DHH people and six relevant stakeholders. The study explored (1) existing road crossing challenges experienced by DHH pedestrians and (2) the perceived benefits, disadvantages, and concerns associated with six commonly investigated visual eHMI concepts: Brake Light, Tracker Light, Text, Symbol, Road-based Projection, and Anthropomorphic.

The focus group study formed part of a broader research project investigating accessible AV--pedestrian communication for DHH people. The quantitative findings from the focus groups, together with a summary of the qualitative findings, have been previously reported in our CHI 2026 paper~\citep{10.1145/3772318.3790738}, which subsequently investigated the effects of visual and auditory eHMIs through a virtual reality-based user study. The present paper provides a more comprehensive account of the qualitative findings from the same focus group study.

\textbf{Contribution Statement.} This research contributes: 
(1) a detailed qualitative account of existing road crossing challenges faced by DHH pedestrians, drawing on lived experiences and stakeholder perspectives; 
(2) an in-depth examination of the perceived benefits, disadvantages, and concerns associated with six commonly investigated visual eHMI concepts, highlighting their potential accessibility barriers; and 
(3) the identification of cross-cutting user needs and design considerations for accessible AV--pedestrian communication, accounting for diverse sensory and communication needs, environmental conditions, and real-world deployment challenges.

\section{Focus Group Study}
We led a multidisciplinary online focus group study on 2nd Aug 2024 to address the gaps in understanding eHMI methods proposed in the current literature. The study was approved by the university ethics committee.

\subsection{Participants}
We recruited the DHH people (N=6) through word of mouth, posters, and social media platforms, while key stakeholders (N=6) such as eHMI researchers, accessibility researchers, HMI industry specialists, and people who work in the charity sector were recruited through research papers, charity networks, social media platforms, and prior project databases. In total, 12 participants (4F, 8M, mean age=35.17, SD=9.20) participated in the study. They were assigned to either a deaf-focused group or a HoH-focused group (see \autoref{table:participants} for characteristics of participants) based on the (1) degrees of deafness described by severity\footnote{\href{https://www.esht.nhs.uk/service/audiology/diagnosis-and-testing/}{NHS: Hearing Loss Diagnosis and Testing}}, (2) research interest, and (3) industry expertise. We aimed to balance people with disabilities and key stakeholders to ensure that a range of perspectives could be presented, thus supporting more inclusive discussions about existing solutions for addressing accessibility challenges associated with interacting with AVs from a pedestrian's perspective \citep{HWANG2020260,Creed17102024,Duarte}.

\begin{table}[htbp]
    \centering
    \caption{Characteristics and professional backgrounds 
    of the focus group participants.}
    \label{table:participants}
    \begin{threeparttable}
    \small
    \begin{tabularx}{\linewidth}{
        @{}
        l
        l
        >{\raggedright\arraybackslash}p{0.30\linewidth}
        >{\raggedright\arraybackslash}X
        @{}
    }
    \toprule
    \textbf{ID} & 
    \textbf{Age} & 
    \textbf{Hearing Characteristics} & 
    \textbf{Professional Expertise} \\
    \midrule

    \multicolumn{4}{@{}l}{
        \textbf{Deaf-focused group ($n=6$)}
    } \\
    \addlinespace[3pt]

    D1 & 30s 
    & Bilateral profound deafness; BSL user 
    & -- \\

    D2 & Mid-20s 
    & Bilateral profound deafness; BSL user 
    & -- \\

    D3 & 50s 
    & Not reported 
    & Human factors and eHMI research involving 
      disabled people \\

    D4 & 30s 
    & Not reported 
    & Human factors, eHMI, and accessible 
      transport research \\

    D5 & 40s 
    & Not reported 
    & Automotive HMI design, with interests in 
      eHMIs and AVs \\

    D6 & 30s 
    & Unilateral profound deafness 
    & Accessibility research focusing on DHH people \\

    \midrule

    \multicolumn{4}{@{}l}{
        \textbf{Hard-of-hearing-focused group ($n=6$)}
    } \\
    \addlinespace[3pt]

    H7 & 20s 
    & Bilateral profound deafness 
    & -- \\

    H8 & Late-30s 
    & Unilateral mild hearing loss 
    & -- \\

    H9 & 30s 
    & Severe hearing loss in one ear and moderate 
      hearing loss in the other 
    & Assistive technology \\

    H10 & Late-40s 
    & Not reported 
    & Human factors and eHMI research with 
      automotive industry experience \\

    H11 & Mid-30s 
    & Not reported 
    & Accessibility research focusing on HoH people \\

    H12 & Mid-30s 
    & Not reported 
    & Accessibility research focusing on HoH people; 
      charity sector experience \\

    \bottomrule
    \end{tabularx}

    \begin{tablenotes}[flushleft]
        \footnotesize
        \item \textit{Note.} Participant IDs consist of 
        the focus group identifier (D: deaf-focused; 
        H: hard-of-hearing-focused) and a participant 
        number (1--12). Group identifiers indicate the 
        focus of the discussion rather than participants' 
        individual hearing characteristics. 
        ``Not reported'' indicates that hearing 
        characteristics were not specified, while a dash 
        indicates that relevant professional expertise 
        was not reported.
    \end{tablenotes}
    \end{threeparttable}
\end{table}

\subsection{Apparatus}
We used Teams as the platform for the online focus group study as it is an essential and powerful tool to the qualitative methodological toolkit~\citep{teams_online_feasibility} and has been used by prior research 
~\citep{Creed17102024,10.1145/3609230,10.1145/3653689}. 
The study was also video-recorded and transcribed by Teams for later analysis. We improved the accessibility of the study by having two interpreters for the British Sign Language (BSL) users in the Deaf group, pinning the interpreters' video feeds to the screen for the BSL users, and enabling the transcript by default for all users. All users knew they could inform the facilitators anytime if they faced any issues. The chat and reaction functions were also enabled but were not used by the participants. Overall, our participants found Teams was acceptable. 

\subsection{Evaluated Concepts}
We reduced the nine visual eHMI design patterns categorised by \citet{DEY_Taming} to six concepts by combining (1) one-dimensional and two-dimensional Abstract Lighting into \textit{Brake Light}, and (2) Eyes, Smile, and Other Anthropomorphic Designs into \textit{Anthropomorphic}, as they all involve human-like expressions. Images and videos were provided with a presentation introduction to help participants understand each concept. Image representations of each eHMI concept were selected based on commonly cited papers from the literature. The video of each condition followed the same implementation for all concepts (except Tracker Light) and the environment as done by \citet{scalability_Mark}.  

\subsubsection{Brake Light}
The Brake Light concept employs an LED bar mounted on the bumper to communicate the AV's state and intention~\citep{Bumber_Light}. The video used in the study had the following implementation: While the AV is driving, the LED bar is glowing statically in cyan. When yielding for a pedestrian, the bar starts to pulsate between on and off at 1 Hz. Once the AV comes to a complete stop, the light bar turns off. In addition, the facilitator also introduced that the light segment can be (1) located at the bumper or windscreen, (2) presented in different sizes/shapes, colours, and animations, and (3) flashing or static to express intention/status. 

\subsubsection{Tracker Light}
The Tracker Light concept is based on the Situational Awareness design pattern~\citep{DEY_Taming}. A square cyan indicator at the bottom of the AV's windscreen appears when the AV detects a pedestrian and points towards the pedestrian to whom the AV intends to yield~\citep{scalability_Mark}. If the pedestrian steps onto the road and starts crossing, the cyan indicator will follow the pedestrian. As we aimed to test the individual visual concepts, we removed the Brake Light that was combined with the Tracker Light by \citet{scalability_Mark}. In addition, the facilitator introduced that the presentation of the light can be in different colours or simply on/off to indicate the intention (e.g., turn on to give way, turn off not yielding, green to give way, red for not yielding).

\subsubsection{Text}
The Text concept displays text to the pedestrian~\citep{Mark_Vision} on a bumper display. While driving, the bumper display will show ``DRIVING". When an AV begins to yield, the text will switch to ``YIELDING"~\citep{scalability_Mark}. When stopped, it displays ``STOPPED". The facilitator also mentioned that a display screen could be placed on the AV in various locations. The AV may use instruction-based text (e.g., ``walk'', ``do not walk'', ``do not cross'', ``please cross'') or status-based text (``braking'', ``driving''). The presentation of the text can be static or flashing.

\subsubsection{Symbol}
The Symbol concept follows the symbol design pattern~\citep{DEY_Taming, symbol} displayed on a bumper display (like the Text concept). The display does not show any additional information and would activate a pedestrian symbol to indicate the AV would yield for the pedestrian~\citep{scalability_Mark}. The facilitator reminded the participants that the display screen can be placed on the AV in various locations; the display shows recognisable symbols used by traffic signs to pedestrians (e.g., a stop sign, pedestrian crossing lines, a walking pedestrian symbol, and other forms of symbols such as the traffic light style). The symbol can be displayed statically, flashing, or in animations.

\begin{figure}
     \centering
     \begin{subfigure}[b]{\textwidth}
         \centering
         \includegraphics[width=\textwidth]{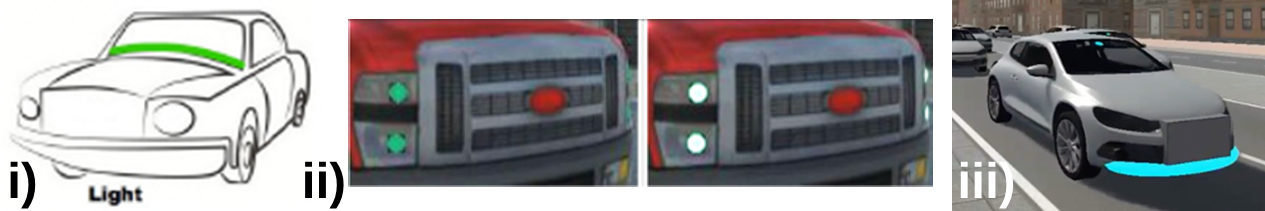}
         \caption{Brake Light: i)~\citep{chang_light}, ii)~\citep{Koen_eHMI}, and iii) the screenshot of the video.}         
         \label{fig:Brake Light}
     \end{subfigure}
     \hfill
     \begin{subfigure}[b]{\textwidth}
         \centering
         \includegraphics[width=0.65\textwidth]{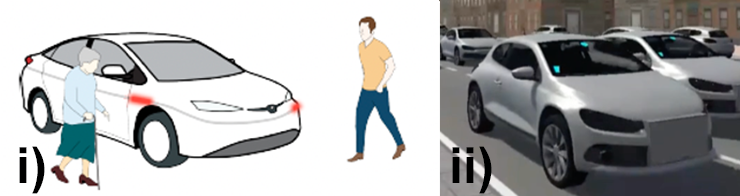}
         \caption{Tracker Light: i)~\citep{Dey_interface}, ii) the screenshot of the video.}
         \label{fig:Tracker Light}
     \end{subfigure}

    \hfill
    \begin{subfigure}[b]{\textwidth}
         \centering
         \includegraphics[width=0.8\textwidth]{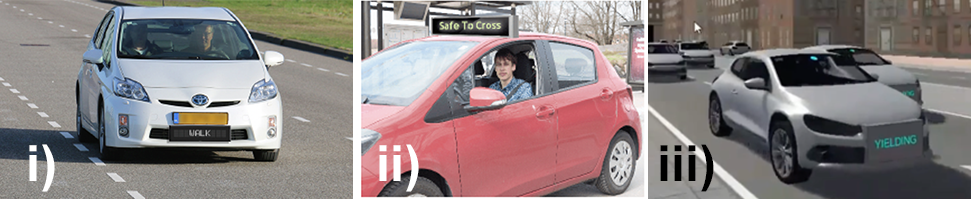}
         \caption{Text: i)~\citep{EISMA_text}, ii)~\citep{Su_ehmi},  iii) the screenshot from the video.}
         \label{fig:Text}
   \end{subfigure}

     \hfill
     \begin{subfigure}[b]{\textwidth}
         \centering
         \includegraphics[width=0.8\textwidth]{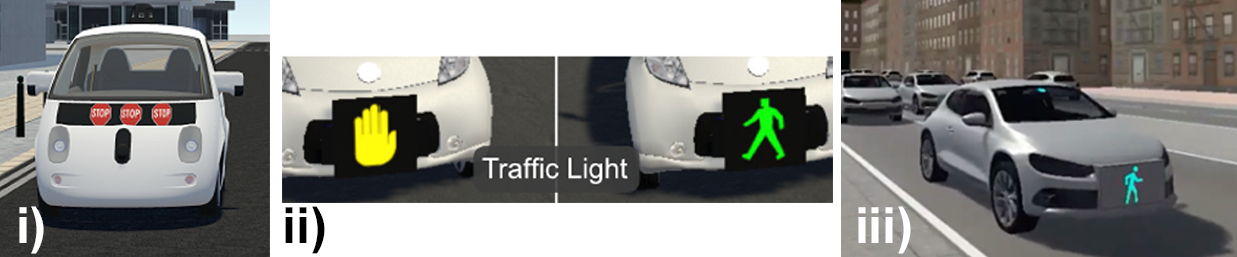}
         \caption{Symbol: i)~\citep{Deb_stop}, ii)~\citep{Hollander_ehmi}, iii) the screenshot from the video.}
         
         \label{fig:Symbol}
     \end{subfigure}

     \hfill
     \begin{subfigure}[b]{\textwidth}
         \centering
         \includegraphics[width=0.9\textwidth]{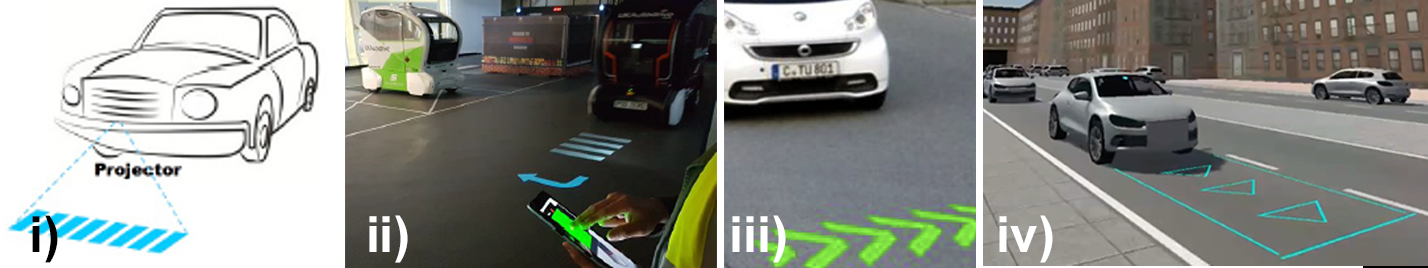}
         \caption{Road-based Projection: i)~\citep{chang_light}, ii)~\citep{CBurns_ehmi}, iii)~\citep{ACKERMANN2019272}, and iv) the screenshot from the video.}
         \label{fig:Projection}
     \end{subfigure}

     \hfill
     \begin{subfigure}[b]{\textwidth}
         \centering
         \includegraphics[width=\textwidth]{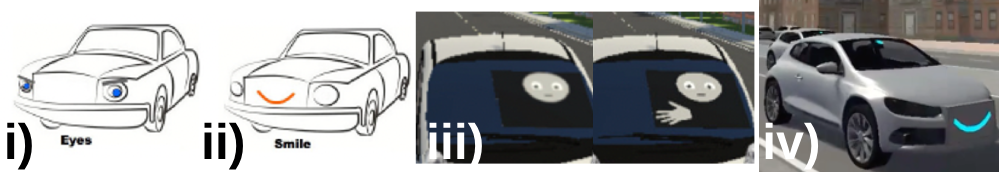}
         \caption{Anthropomorphic: i) and ii)~\citep{chang_light}, iii)~\citep{Hollander_ehmi}, and iv) the screenshot from the video.}
         \label{fig:Anthropomorphic}
     \end{subfigure}
        \caption{Overview of the six visual eHMI concepts presented 
during the focus group study, including examples from 
previous research and screenshots from the video 
demonstrations viewed by participants.}
        \Description{A composite figure illustrating six visual 
external human--machine interface (eHMI) concepts arranged 
in six rows. Each row presents examples from previous 
research alongside a screenshot from the video shown 
during the focus group study. 
(a) Brake Light uses illuminated light bars to communicate 
vehicle intention. 
(b) Tracker Light uses a light indicator to communicate 
pedestrian detection. 
(c) Text displays written messages on the vehicle. 
(d) Symbol uses graphical icons, such as a walking 
pedestrian or a raised hand. 
(e) Road-based Projection projects crossing-related 
information, including lines and arrows, onto the road 
surface. 
(f) Anthropomorphic uses human-like features, including 
eyes, smiles, and gestures, to communicate with pedestrians. 
The video screenshots show a consistent silver automated 
vehicle with cyan eHMI signals in an urban street environment.}
        \label{fig:eHMIConcept}
\end{figure}

\subsubsection{Road-based Projection}
The Road-based Projection concept was based on the prior works in projection design pattern~\citep{Projection3, Projection2}. Once the AV begins to yield, it projects a rectangle with triangles representing arrows up to 10 m in front of the car. The projection moves with the AV until it is 10 m away from its yielding position. At this point, the end of the rectangle represents the line that marks the spot where the AV will stop. The AV will continue to come closer to the yielding line. Once stopped, the stopping line will remain present~\citep{scalability_Mark}. The facilitator also explained that this concept can project information not just in front of the AV but also on the side of the AV. The projected content typically includes zebra crossing lines and arrows. 

\subsubsection{Anthropomorphic}
We simplified the design patterns introduced by \citet{DEY_Taming} by combining ``Eyes", ``Smiling", and ``Other Anthropomorphic" into Anthropomorphic. For the video presentation of this eHMI design, we implemented the same Smiling AV concept as described in~\citep{scalability_Mark}, where the anthropomorphic interface is displayed through the AV’s bumper display with a ``mouth" on it. If the AV is not yielding, the mouth is represented as a horizontal line: a neutral expression. If the AV is yielding to a pedestrian, the mouth turns from the horizontal line into a smile. We also included the anthropomorphic images in~\citep{chang_light,Hollander_ehmi}.

The facilitator also introduced a display screen for displaying the Anthropomorphic interface, which could be placed in various locations. The anthropomorphic signs may have different meanings, e.g., eyes or an animated face with eyes~\citep{smartphone} are used for showing the AV’s situational awareness; ``smile"~\citep{chang_light} is used for indicating the intention to yield; simulated hand gestures with either physical hand~\citep{smartphone} or a robotic avatar with a hand~\citep{Hollander_ehmi} are used for instructions.

\subsection{Procedure}
All participants were contacted by email before the event to read an information sheet detailing key activities and responsibilities during the focus group. They also completed a consent form before the focus group date and were asked about any accessibility requirements to make the study accessible to them. 

The focus group study for both groups was conducted on the same day. The study began with an introduction from the research team detailing the research brief and the main activities that will occur later. Participants were encouraged to share their perspectives and were told that there were no right or wrong opinions. Each group of participants was then assigned to the break-out rooms on Teams. The main activities were to (1) discuss existing challenges related to road crossing as a pedestrian and (2) discuss (benefits, disadvantages, and concerns) the six chosen eHMIs. 

For the first activity, participants were invited to share their experience (target user) or expertise (other stakeholders) around challenges with today's road crossing (e.g., traffic lights, zebra crossing, junctions without any road infrastructure and crossing lines). Deaf and HoH participants were invited to speak first; then, each user took turns sharing their thoughts. At the end of this session, the facilitator would wrap up. Before moving to the next activity, the facilitator would ask participants if there was anything to add. The first activity took around 90 minutes, including breaks.

A lunch break was provided after the first activity, followed by a high-level introduction to eHMI delivered by the facilitator in each group. The introduction covered what eHMI is and why it might be needed, and it was explained that the focus is on visual eHMIs used on the AVs. Participants were informed that the communication should be done solely via the AVs without help from external sources like traffic lights and crossing lines. Opportunities for questions were provided after the introduction.  

The second activity started when there were no more questions from the participants. For each eHMI, the facilitator delivered a short introduction, and participants could see the images and video presentation of the eHMI concept. They were then asked to take turns sharing their perspectives on the benefits, disadvantages, concerns, and barriers regarding the eHMI to be discussed. Before going to the next eHMI concept, the facilitator would ask participants for any additions. The second activity took around 150 minutes, including breaks.

After completing these two activities, participants completed a questionnaire assessing their perceptions of the six visual eHMI concepts (mental workload, understandability, trust, usefulness, satisfaction, perceived safety) and the general necessity and reasonability of visual eHMI concepts. The quantitative measurements and corresponding findings have been reported in~\citep{10.1145/3772318.3790738} and are therefore not presented in this paper. 

We then thanked the participants for their participation and informed them about the arrangements for receiving  a \pounds300 gift card as compensation. All group 
activities were video-recorded and transcribed using Microsoft Teams for subsequent analysis.

\subsection{Qualitative Data Analysis Process}
Following the thematic analysis guidelines outlined by \citet{Braun2021}, two researchers (the first and second authors), who conducted the study, examined the data. Both researchers were involved in all stages of the thematic analysis and met regularly to review the findings. A third researcher was involved in the final phase of the write-up.

\begin{table}[ht]
\small
\caption{Current challenges of road crossing reported in the HoH-focused group}
\begin{tabular}{{p{0.25\textwidth} p{0.75\textwidth}}}
\hline
        Themes & Items\\
        \hline
        \textbf{Unreliable Other Road Users} &  
        1. People's behaviour in the presence of emergency vehicles might be more erratic and more difficult to anticipate.
        
        2. Vehicles failing to signal before turning at multi-way junctions.
        
        3. Careless drivers driving in the wrong direction.
        
        4. Unreliable driving behaviour affecting pedestrians' trust in drivers.
        \\\hline
         
        \textbf{Overwhelming} & 
        1. Too much surrounding sound.
        
        2. Car parks have too many visual cues to consider.
        
        3. Visiting unfamiliar environments, cultures, and countries.
        
        4. Overusing visual cues on the vehicles and infrastructure can be overwhelming.
        
        5. Social elements such as conversation with peers while crossing.
        \\\hline

        \textbf{Skills/Abilities} &
        1. Children generally have limited ability to judge vehicle speeds. This is more challenging for hard-of-hearing children.
        
        2. Unable to hear vehicles, electric vehicles, and bikes approaching.
        
        3. Windy weather makes it even harder to hear the sound.
        
        4. Difficulty localising emergency vehicle sounds due to limited access to directional auditory cues.
        \\\hline

        \textbf{Infrastructure} &
        1. Lack of infrastructure to indicate the presence of pedestrians to the drivers visually.
        
        2. Lack of infrastructure to show pedestrians visually that no car is coming.
        \\\hline
        
        \textbf{Traffic}&
        1. Obstructed views due to parked cars, especially larger vehicles like vans. This is worse on busy roads without any crossing infrastructure.
        
        2. Overly crowded roads can be a challenge.
        
        3. Car parks are also as challenging as crossings due to cars coming from different directions, turning, and reversing.
        \\\hline

        \textbf{Hearing Aids}&
        1. People may not have hearing aid devices.
        
        2. Hearing aids picking up unrelated auditory cues from the environment.
        \\\hline

        \textbf{Explicit Cues}&
        1. Misinterpretation of drivers' hand gestures.
        
        2. Even indicating signals could be confusing in complex infrastructures such as roundabouts.
        
        3. Flashing the headlights is more useful than gesturing. Hand gestures may be invisible or hard to see with bright sunlight and windscreen reflection during the day and simply hard to see at night.
        
        4. Flashing headlights from the driver can be disturbing and sometimes not visible.
        \\\hline
        \end{tabular}
    \label{table:dhhchallenge}
\end{table}
\begin{table}
\caption{Current challenges of road crossing reported in the deaf-focused group}
\begin{tabular}{p{0.25\textwidth} p{0.75\textwidth}}
    \hline
        Themes & Items\\
        \hline
        
        \textbf{Weather/Visibility}& 
        1. Difficult to see traffic lights and certain signs due to reflection or bright light. 
        
        2. Rain streaming down on the face can cause visibility issues.
       
        3. Flooding on the pavement and gutter overflow can change the decision-making.
        
        4. Limited visibility on narrow roads and bendy roads.
        
        5. Parked vehicles narrow the road and restrict the view to navigate and  to see vehicles and cyclists. 
        \\\hline
        
        \textbf{Skills/Abilities} & 
        
        1. Unable to hear fast-moving emergency vehicles, especially coming from behind or making a sudden sharp U-turn.
        
        2. Deaf pedestrians, especially those whose hearing levels are different between ears, have difficulties with sound localisation.
        
        3. Children can have limited road safety awareness; this is more of a challenge for deaf children.
        
        4. Electric vehicles/e-scooters are challenging to hear.
        \\\hline

        \textbf{Regulation} & 
        1. No regulation on defining sound characteristics of EVs makes them harder to identify.
        
        2. Traffic rules may be different across countries (driver and pedestrian).
        \\\hline
        
        \textbf{Infrastructure} & 
        1. Many places have no lanes for e-scooters and bikes, so they take the pavement. Consequently, if there is a group of them, it could disorient deaf people.
        
        2. Roads have no clear signage leading to the pedestrian not knowing where to look.
        
        3. Bad road infrastructure may end up being worse, e.g., floating bus stops make it difficult for pedestrians, cyclists, and people to get off the bus.
        \\\hline

        \textbf{Social} &
        1. Peer pressure, such as friends who have already crossed and are waiting for them or urging them to cross.
        
        2. Invisible disability, where drivers and other road users do not know they are disabled.
        \\\hline
        
        \textbf{Cultural} &
        1. Mixed population with different crossing cultures.
        \\\hline
        
        \textbf{Hearing Aids} & 
        1. Hearing aids may not be available.
        
        2. Hearing aids may not capture the sound of fast-moving vehicles.
        \\\hline

        \textbf{Distraction} & 
        1. Smartphone video calls can affect crossing.
        \\\hline

    \end{tabular}
    \label{table:deafchallenge}
\end{table}

\section{Results and Discussion: Current Challenges in Road Crossing}\label{Current Challenges in Road Crossing}

\autoref{table:dhhchallenge} and \autoref{table:deafchallenge} present the road crossing challenges identified in the HoH-focused and deaf-focused groups, respectively. We report the findings separately to preserve the context of each group's discussion and highlight the range of challenges raised in relation to different sensory abilities, skills, and lived experiences. This distinction can help relevant stakeholders better understand the diverse accessibility needs of DHH pedestrians.

Several of our findings align with prior research. For instance, deafness is less readily identifiable than disabilities associated with visible mobility aids, such as wheelchairs or white canes \citep{street_crossing_disability}. This lack of awareness can lead to frustration among drivers who repeatedly honk at deaf pedestrians without realising that their auditory signals may not be perceived. Drivers and other road users should therefore be more aware of non-visible disabilities and consider using multiple communication modalities.

Cyclists riding on pavements were also identified as a challenge for deaf pedestrians, which confirms the findings in \citep{street_crossing_disability}. The emergence of micromobility devices, such as e-scooters, may further exacerbate this challenge, particularly when these devices approach deaf pedestrians from behind. The increased need for vigilance on pavements may divert pedestrians' attention away from other traffic-related information, potentially affecting their road crossing experience. These findings highlight the need for dedicated cycling infrastructure and the regulation of pavement use by cyclists and e-scooter users.

Beyond infrastructural improvements, we recommend considering regulatory requirements for Acoustic Vehicle Alerting Systems (AVAS) on e-scooters. \citet{AVAS_Escooters} suggest that AVAS on e-scooters can benefit pedestrians, although further research is needed to balance detectability and annoyance across different environments. Existing vehicle AVAS may also require further optimisation. For instance, \citet{xu2027haptic} reported difficulties among disabled pedestrians in detecting AVAS under loud background noise in a virtual reality simulation. 

Prior research involving nondisabled pedestrians has also identified challenges associated with peer influence \citep{Pfeffer25032013}, cultural differences \citep{cultural_crossing}, and mobile phone conversations \citep{smartphone_crossing}. These findings suggest that road crossing challenges are shaped not only by pedestrians' sensory abilities but also by social, cultural, and attentional factors that can influence risk perception and crossing decisions.

Our findings also inform future AV and eHMI research. AV researchers should consider how automated driving systems can mitigate risks associated with unreliable or careless behaviours exhibited by other road users (see \textit{Unreliable Other Road Users} in \autoref{table:dhhchallenge}). When designing auditory eHMIs, researchers should account for sound-related accessibility challenges, such as difficulties in sound localisation \citep{hearing_aid_location, hearing_aids_can_fail}. More broadly, eHMI researchers should consider multimodal communication approaches that accommodate diverse sensory abilities while ensuring accessibility and scalability across pedestrians \citep{scalability_Mark,Asha_wheelchair,Mark_Vision}. The potential benefits of multimodal eHMIs for pedestrians with diverse sensory disabilities are supported by findings from a series of virtual reality studies involving disabled participants~\citep{xu2027haptic,10.1145/3772318.3790738,10.1145/3772318.3791557,xu2027sendaudio}.

\section{Results and Discussion: User Needs for eHMI Concepts}
An inclusive design should accommodate users' needs regardless of their abilities. Therefore, we present findings on user needs identified by both groups. We first discuss general user needs that apply across eHMI concepts, followed by concept-specific findings.

\subsection{General User Needs for all eHMI Concepts}\label{sec:General_needs}
\subsubsection{Education} Regardless of the employed eHMI, participants mentioned that there is a need to educate the public about the eHMI that will be used; possibly, this can be done through a national campaign. This education is crucial for the general public to understand and be aware of the changes in road crossing that AV would make. This user need is prevalent in broader AV discussions as well~\citep{jansen2024visualizing}.

\textbf{eHMI Design}. There are three higher-level user needs regardless of eHMI design. 

1) There is a need to have a clear state change design so that pedestrians can see the state change of the AV or the intention of the AV, e.g., from slowing down to entirely stopped, from stopped to moving off. 

2) The AV should not give crossing advice as it creates liability issues. The crossing decision should be made by the pedestrian (similarly to \citet{status_zhang}). The issues of liability and legibility discussed in our focus group have been reported in prior works, where Volvo\footnote{\href{https://www.media.volvocars.com/global/en-gb/media/pressreleases/237019/volvo-360c-concept-calls-for-universal-safety-standard-for-autonomous-car-communication1\#}{Volvo: Volvo 360c Concept}} suggests to not instruct others what to do next to avoid potential confusion, in line with~\citep{status_zhang,FAAS2020171} which suggests that it should signal its own state/intent rather than instruct others. Although \citet{ACKERMANN2019757} found that instructions were preferred over information about the AV's status, we recommend communicating vehicle states and intentions rather than giving crossing instructions to avoid potential ambiguity and liability concerns. This was also the suggestion given by ISO technical report~\citep{iso23049}. 

3) They argued that most current eHMIs are one-way communication. There is a need to enable AVs to support two-way communication to deal with conditions like pedestrians waiting for the taxi or invoking the decision of crossing. Enabling two-way communication between AVs and pedestrians remains a relatively underexplored research area. An early example is the work by \citet{Epke_2_way}, which explored how pedestrians could communicate their crossing intentions through gestures to increase the likelihood of the AV yielding to them.

\begin{enumerate}
    \item[] H10: ``Let people see that there is difference between the two different states."
    \item[] D3: ``This is now given an instruction to the pedestrian and that then has potential liability issues if the pedestrian follows that and there was an error with the other AVs."
    \item[] D3: ``The choice has to be down to the pedestrian."
    \item[] D1: ``What if I was waiting for a taxi, and I didn't necessarily wanna cross? How would I tell the car" Replied by D4: ``That does open up scope for a two way communication. So if there is way for the car to interpret a signal that a pedestrian gives, then it could respond immediately with another phrase." 
\end{enumerate}

\textbf{Accessibility and Inclusion}. Participants from both Deaf group and HoH group expressed the needs for wider accessibility and inclusiveness, such as (1) ensuring the eHMI works under different weather and light conditions, (2) ensuring the use of colour is always clear under weather and light conditions, but also accessible for colour-blind people, and (3) making eHMI feasible for a wider audience, e.g., low vision and blind people, children, colour-blind people, and people with multiple disabilities. 

Multimodal interaction~\citep{multi_modal_dey,Asha_wheelchair,Mark_Vision,mark_include_impairment} could help make eHMIs more accessible and inclusive, as suggested by our participants. Participants recommended that AVs employ multiple types of eHMIs so that pedestrians can rely on the cues that best suit their individual needs (e.g., dyslexic pedestrians could rely on Brake Light signals, while pedestrians with colour vision deficiencies could rely on text or symbols). Despite growing interest in making eHMIs accessible to disabled people~\citep{Mark_Vision,cognitive_impairment,Asha_wheelchair,xu2027haptic,xu2027sendaudio,10.1145/3772318.3791557,10.1145/3772318.3790738}, research in this area remains limited compared with studies involving nondisabled pedestrians. Furthermore, existing research has predominantly focused on individual impairments, potentially overlooking the experiences of people with complex accessibility needs or multiple disabilities~\citep{Arthur_multiple_disabilities}. \citet{xu2027haptic} demonstrated the value of involving participants with diverse disabilities in eHMI research, revealing shared and differing accessibility needs and design trade-offs that may otherwise remain overlooked in studies focusing on a single impairment. Further research involving people with diverse disabilities is needed to inform the design and evaluation of accessible and inclusive eHMIs.

\begin{enumerate}
    \item[] H11: ``Colour blindness green and red are basically the same thing, so there needs to be some kind of design that don't show things to colour alone. You'd be some kind of another visual."
    \item[] H12: ``If you dyslexic, you've got some redundancy with the fact that it's not the only communication method. Again, younger children, it's not perfect."
    \item[] D2: ``The weather conditions that would affect the light."
    \item[] D1: ``For them, you know some of the visual impairment, perhaps that might not be the best solution. You know, they would probably want an audible cue as well."
\end{enumerate}

\textbf{Vehicle-to-X Communication}. Participants requested that vehicle-to-vehicle communication should be a must (connected automated vehicles concept \citep{connected_AV}) so that they are confident that they can cross roads with multi-lane traffic. In addition, as it is not clear whether there will be manual vehicles on the road with AVs, participants argued that if manual vehicles are on the road, the AV should display the information 360$^{\circ}$ so that human drivers in the manual vehicles can understand the AV's intention. One concept explored in AV-human driver communication, at T-junctions, is to signal the AV's intention through a 360$^{\circ}$ LED light-band \citep{manual_AV_com}. This type of concept would also benefit the cyclists \citep{vehicle_cyclist} and pedestrians \citep{Mark_Trucks}. Latest studies by \citet{xu2027haptic,xu2027sendaudio} both showed benefits of Vehicle-to-Pedestrians communication with disabled people. However, deployment feasibility remains as a main concern \cite{xu2027sendaudio}. 

\begin{enumerate}
    \item[] H11: ``If there's no feedback on the front and rear of the car, I mean, like H10 was saying earlier, if we get to a stage where everything's autonomous and we've got these little hives of networks that go on between the cars and it's not a big issue, but if the car has to exist as a singular thing, it has to give 360 feedback."
    \item[] H10: ``Unless you've got infrastructure and vehicle-to-vehicle communications, you don't know what anybody else is going to do."
\end{enumerate}

\textbf{Maintenance}. The maintenance of the eHMI displays is critical, which has not been discussed in early works. Like the tyre air pressure detection system, some sensors should detect whether the eHMI display is well-maintained, functional, clear, and visible. A simple pre-journey inspection procedure for eHMI displays could also be introduced, extending existing vehicle safety and maintenance checks, such as ensuring that exterior lights are clean and functioning correctly, as outlined in the UK Highway Code\footnote{\href{https://www.gov.uk/guidance/the-highway-code/annex-6-vehicle-maintenance-safety-and-security}{The Highway Code: Vehicle maintenance, safety and security}}.

\begin{enumerate}
    \item[] D2: ``If it hasn't been maintained and it's dirty and it's obscured."
    \item[] D1: ``Just on that point of car maintenance, really, it would have to be something that's really straightforward and easy to fix."
\end{enumerate}

\subsection{Brake Light}
\subsubsection{Benefits}
Most participants perceived the Brake Light concept as clear and easy to see at night. They liked that the design is down to the pedestrian to make the crossing decision, avoiding liability issues. In addition, they argued that from the manufacturer's point of view, it is easy to implement and does not affect the vehicle branding. 

\begin{enumerate}
  \item[] H7: ``It's clear."
  \item[] D3: ``It is relatively easy to implement in as far as manufacturers concerned."
  \item[] D3: ``It is still down to the pedestrian to determine whether they understand that whether they accept that and whether they decide to cross."
  \item[] D3: ``It doesn't affect the branding of the vehicle."
\end{enumerate}

\subsubsection{Disadvantages}
\textbf{Visual Attention Demand}. When the lights are displayed at the bottom or lower end of the AV, participants mentioned that this would draw their attention to the floor, which takes away their attention from the next lane while crossing. \citet{info11010013} suggest that the roof, windscreen, and grill-mounted eHMIs yielded smaller crossing decision time when the AV approached and slowed down. However, there is no attempt to understand how display locations affect the pedestrian's attention to the next lane of crossing. Future work could compare how these locations affect pedestrians' visual attention demand. 

\begin{enumerate}
    \item[] H8: ``You'd be looking directly, you know, at eye level rather than as opposed to looking at the ground."
    \item[] H12: ``You've got more of a likelihood to see what's going on in that 2nd lane of traffic. If it's further up."
\end{enumerate}

\subsubsection{Concerns}
\textbf{Clarity}. Despite the concept being clear, participants expressed concerns regarding certain design patterns that may reduce the clarity of the AV's intention or confuse the pedestrian. For instance, both groups raised concerns about using a flashing light design to express the AV's intention. They mentioned that flashing itself may not deliver a clear message to the pedestrian that the vehicle will stop for the pedestrian and people unfamiliar with AVs might perceive this as an aesthetic/customised feature of an AV rather than a means of communication. In addition to these novel findings, they also raised concern regarding the choice of colour in this concept, e.g., if traffic light colours (green and red) are used, it is unclear if the colour stands for pedestrians or AVs. There are attempts to understand the choice of colour among nondisabled people \citep{Light_presentation,colour_blindness,BAZILINSKYY2021103450}, but further investigations are needed to test with under-represented groups. Meanwhile, a national campaign of eHMI education could address the clarity issue of the eHMI.

\begin{enumerate}
    \item[] D5: ``Flashing on its own doesn't really mean anything."
    \item[] D1: ``In terms of colours around the design, traffic lights with red meaning stop, you know, green meaning go." D3: ``But does that mean for the car or for the pedestrian?"
    \item[] H9: ``My sort of perception of it is that it's just a fancy car that's got fancy lights."
\end{enumerate}

\textbf{Visibility}. The visibility of lights can be an issue, especially for people with astigmatism. Participants, including one HoH participant who also experienced astigmatism, argued that astigmatism makes it difficult to see the light at night. In addition, they argued that using a flashing light design may make it difficult to see during daylight. As discussed in the Accessibility and Inclusion needs (see Section \ref{sec:General_needs}), co-designing multimodal eHMI with disabled users would address this concern.

\begin{enumerate}
    \item[] H9: ``I'd be interested to see what it looks like at night as well though, cause I've got astigmatism, so the light does that at night, you know, it sort of does a starburst."
    \item[] D5: ``Super bright, nice sunny weather like we experiencing right now, it could actually affect the perception of the flashing lights."    
\end{enumerate}

\textbf{Distraction}. Participants were concerned that flashing the light may distract human drivers from the opposite direction. This is a novel and valid concern in mixed-traffic environments where the roads have both manually driving vehicles and automated vehicles. Work needs to be done in the real world to ensure the lights are visible but do not distract the other road users.

\begin{enumerate}
    \item[] D4: ``What's the effect on other drivers? Driving the opposite direction? Is it distracting?"
\end{enumerate}

\subsection{Tracker Light}
\subsubsection{Benefits}
Participants believed this concept was good as it showed that the AV identified them while waiting. They suggested that the Tracker Light concept would be a good addition when coupled with another concept to provide additional information which could make pedestrians feel more secure.

\begin{enumerate}
    \item[] D3: ``If you stand at the side of the road, it shows it is seeing you."
    \item[] H12: ``Mainly sort of value that I could see in that is if it's coupled potentially with something else, because the idea of it tracking you across the road." 
    \item[] H12: ``Like an additional piece of information to make you feel more secure, not the actual informative thing that helps you to decide whether you can cross or not."
\end{enumerate}

\subsubsection{Disadvantages}
\textbf{Clarity}. Participants were told that turning on the tracker light meant the AV would stop for the pedestrian. However, they argued that there was no feedback to say it was safe to cross. They further raised concerns that the concept may not be straightforward for a child to understand. We recommend not using the Tracker Light concept alone; use it with concepts that can give a clear stop message.

\begin{enumerate}
    \item[] H11: ``There's no feedback to say now is a safe time to cross."
    \item[] H8: ``Just not effective as well."
    \item[] H8: ``A child would not understand that at all."
    \item[] D3: ``There's no sense of I've now stopped."   
\end{enumerate}

\textbf{Visual Attention Demand}. Participants argued that it is unlikely for pedestrians to look at the tracker while crossing; they also noted that doing so could be dangerous, as it may distract them from their surroundings and increase the risk of accidents. They suggested that pedestrians should pay attention to the crossing activity, such as the next crossing lane, to ensure safety rather than looking at the tracker. In addition, participants mentioned that adding more lights to a car may make it more confusing, considering the number of light sources already built into the vehicle. These novel findings suggest that the tracker concept may not produce meaningful value while crossing and may cause distraction.

\begin{enumerate}
    \item[] H8: ``You don't even have to look at the car."
    \item[] H9: ``You should already be looking into the next lane because you're trying to see if there's any car coming in that lane, because you're already in the middle of that first lane, so that you know you're safe because that car stops."
    \item[] D3: ``Tracks you across the road that feels a bit creepy to me, that's sort of watching you cross but also it does require that you keep looking at the car. You know it almost has no purpose."
    \item[] D5: ``There's no point of displaying anything if there's nobody to see it."        
\end{enumerate}

\textbf{Scalability}. Participants raised doubts about how this concept would work if the number of pedestrians increased. Tracker Light may only work when there are a few people, as the design may only be capable of tracking or displaying a limited number of people. Early explorations have also discussed and confirmed this~\citep{scalability_Mark, Dey_interface, SA_issue_2,Dey_scalable}.

\begin{enumerate}
    \item[] D3: ``If there's a person on either side, are the two blips dots, and do they then move across and at some point do they cross over? And how do you know which dot you're following when they cross over."
\end{enumerate}

\textbf{Visibility}. Participants raised several visibility issues of the tracker under different conditions. The tracker may not be visible due to its size under weather conditions such as heavy rain, bright light, and thick fog; it may be perceived as a flare from sunlight or street lights. In addition, the tracker may not be obvious enough when viewed from a distance; it might resemble other features inside the car.

\begin{enumerate}
    \item[] D2: ``Weather conditions, if there's heavy rain or really bright glare again, if that, If someone can't see the dots or the the change of the dot colour. Thick fog."
    \item[] H12: ``From a distance, it looks far too much. Like just something in the car and it's not obvious enough."
    \item[] H10: ``You could actually mistake it for just glare on the windscreen moving across as the vehicles naturally moving."
\end{enumerate}

\subsubsection{Concerns}
\textbf{Ethical}. Despite the Tracker Light design being intended to deliver the message that the AV noticed you, participants raised the concern that some people might not like being pointed at (the tracker light might replicate pointing out the pedestrian). This ethical concern has not been mentioned in early research.

\begin{enumerate}
    \item[] H10: ``There's an issue some people don't like being pointed at."
    \item[] H12: ``There are cultural norms around being pointed out or not."
\end{enumerate}

\textbf{Positioning}. Placing the tracker at the bottom of the windscreen can be an odd position for the eyes to see. It is also not easily visible to shorter individuals, making it less user-friendly for them to see the tracker. This concern can be addressed by user studies with individuals with different heights to ensure the positioning of the tracker is accessible and inclusive.

\begin{enumerate}
    \item[] D6: ``Come in an odd position."
    \item[] H8: ``They might not actually be tall enough to actually see the lights."
\end{enumerate}

\subsection{Text}
\subsubsection{Benefits}
Participants believed that text is effective, clear, and unlikely to be misinterpreted if you know the language. Text can be useful to add information. The display panel used to display text allows it to display any standardised messages. Hence, it also opens up two-way communications.

\begin{enumerate}
    \item[] H8: ``Most effective here."
    \item[] H12: ``It could be quite useful for adding information."
    \item[] D5: ``This is quite clear once you understand the language and you've got ability to read the text."
    \item[] D3: ``Positive point of view that does open up scope for a two-way communication."   
\end{enumerate}

\subsubsection{Disadvantages}
\textbf{Visual Attention Demand}. Participants argued that Text may take longer to process and that it would be a lot of extra attention to check each Text displayed by every AV when you cross the road. This has been confirmed by \citet{text_light} where Text held attention for a more extended period compared to flashing-light eHMI (similar to Brake Light in our study). We recommend using a single word for each driving stage (e.g., driving, yielding, stopped) to simplify the effort. In addition, employing the Text concept with the Brake Light concept that can easily be captured by a human's peripheral vision would reduce the visual attention demand at the beginning \citep{text_light}.

\begin{enumerate}
    \item[] D4: ``There's very little kind of room for misinterpretation. When it was written out, but it takes longer."
    \item[] D6: ``It's a lot of extra attention and work you have to do, right. You have to look at every car and understand, you know, what it's saying on each of them."
\end{enumerate}

\textbf{Readability}. The readability of the text from a distance is another disadvantage of this concept. This has also been raised in the literature, e.g., \citet{distance_read} found that Text is harder to read from a fixed distance than Symbol. This challenge can be alleviated by changing the colour of the text to represent different driving stages (driving, yielding, stopped) or coupling the Text concept with other visual concepts that can be seen from a distance.

\begin{enumerate}
    \item[] H12: ``You're probably not going to pick it up from a distance."
\end{enumerate}

\textbf{Inclusion}. The accessibility of this concept was discussed; it is not so inclusive to dyslexic people, and it generates language barriers for people who do not understand the language, including kids. This can be addressed by a multimodal eHMI concept, see Section \ref{sec:General_needs}.

\begin{enumerate}
    \item[] D5: ``So the challenge there will come from people who cannot speak or understand written language. I'm dyslexic myself, so I always pay extreme attention to any text-based interface."
    \item[] H8: ``Say for instance, as a dyslexic person that can't read." 
    \item[] H10: ``There's gonna be a bit harder for little kids as well, who have only just learned how to read and stuff." 
\end{enumerate}

\subsubsection{Concerns}
\textbf{Visual Attention Demand}. Participants raised concerns regarding visual attention demand when displaying fine details in text. This has been raised in the literature as well \citep{Dey2022_text,DEWINTER2022100643}. This concern can be addressed by simplifying the number of words to be displayed, as discussed earlier, only use one word for each driving stage.

\begin{enumerate}
    \item[] H12: ``For indicating that it's slowing down to a point where you can cross or whatever having anything with fine detail is going to be confusing."
\end{enumerate}

\textbf{Display Board}. The display system used to display the text, whether it is a board or monitor, may add to the cost of the car, resulting in more energy consumption, and, even worse, not many existing vehicles would have space to display this large text. These novel findings regarding energy consumption, costs, and vehicle designs would require inputs from manufacturers to ensure (1) the vehicle has sufficient space to display the eHMI, (2) adding eHMI would not significantly increase the costs, and (3) the use of eHMI should be energy efficient.

\begin{enumerate}
    \item[] H10: ``That's going to add to the cost of the car."
    \item[] H11: ``It's to make them aerodynamic and this would result in more energy consumption overall for all cars if we did this."
    \item[] H10: ``The front end will have more or less space for you actually put that kind of signage in it. So you know if you've got something like a huge SUV, you've got tons of space to make the text really big and make it much less ambiguous. But you know, something like, you know, my first car Hyundai I-10 has got like a tiny little grill at the front."   
\end{enumerate}

\textbf{Clarity}. Depending on the choice of words, participants raised concerns about whether the displayed text is the intention of the AV or the instructions to the pedestrian (same as traffic light concerns under the Brake Light concept \citep{Light_presentation}). This can be addressed by only displaying words that describe the intention of the AV (driving, yielding, stopped) and through a national campaign of eHMI education. \citet{EISMA_text} found that the egocentric (walk, don't walk) message is clearer than the status (driving, yielding); we decided not to recommend this as it could raise liability issues, as we discussed in Section \ref{sec:General_needs}, instructions should be avoided, and the pedestrians should make the decision. 

\begin{enumerate}
    \item[]  D4: ``Is it the action for the car or the car is doing or is it the action for the pedestrian?" 
\end{enumerate}

\subsection{Symbol}
\subsubsection{Benefits}
Participants mentioned that symbols/icons are clear, easy to understand, recognise, and cohere. They also added that they would notice this eHMI the most. The use of symbols/icons also overcomes problems with language understanding.

\begin{enumerate}
    \item[]    H9: ``I like the symbols of also like that makes the most sense to me."
    \item[]    H9: ``I think the symbols are definitely the thing that I would notice the most."
    \item[]    D3: ``Conceptually, using an icon does overcome problems with language understandability."
    \item[]    D2: ``They're really easy to recognise."
\end{enumerate}

\subsubsection{Disadvantages}
No clear disadvantages of the symbol were discussed.

\subsubsection{Concerns}
\textbf{Liability}. Participants argued that some symbols may be perceived as an instruction or suggestion, leading to liability issues. For instance, they may perceive the walking man symbol as information that they are safe to cross. However, traffic signing systems typically use shapes and colour to indicate the nature of the message, e.g., triangles give warning, circles give the order, and rectangles provide information\footnote{\href{https://www.gov.uk/government/publications/know-your-traffic-signs}{UK Government: Know Your Traffic Signs}}. Presenting the symbol alone only provides a context and should not be perceived as an  "order" to the pedestrian. Therefore, a national campaign for eHMI education must ensure the public does not perceive the symbol as instruction.

\begin{enumerate}
    \item[]    D3: ``My greater concern with this, is that this is now given an instruction to the pedestrian and and that then has potential liability issues if the pedestrian follows that and there was an error with the other car, you know, in the outside lane or something else happened." 
\end{enumerate}

\textbf{Learning Curves}. Participants raised concerns over the learning curve if different manufacturers use different symbols to express the same thing, similar to what they do with tail light designs across manufacturers. This can be resolved by having regulations and standards in place, just like the regulations for the car dashboard symbols.

\begin{enumerate}
    \item[]   D3: ``But the choice of icon would need to be standardised, I think between vehicles. Otherwise, you see a certain symbol. And what does that mean and all that car's got a different symbol, but they might actually mean the same thing or slightly different. So there is a learning associated with that." 
\end{enumerate}

\textbf{Display Board}. As the display is critical to this concept, participants raised the concern that it is necessary to ensure it is well maintained and not dirty or obscured. This aligns with the general user needs of maintenance that is mentioned in Section \ref{sec:General_needs}.

\begin{enumerate}
    \item[]    D2: ``If it hasn't been maintained and it's dirty and it's obscured."
\end{enumerate}

\subsection{Road-based Projection}
\subsubsection{Benefits} 
Participants argued that the Road-based Projection concept clearly communicates intention and that knowing where the AV will stop is useful. They also suggested that from the manufacturer's perspective, they would love this idea because it speaks of luxury.

\begin{enumerate}
    \item[]    D5: ``The good sort of intention behind that strategy is the fact that we communicate the future intention clearly."
    \item[]    H12: ``I quite like that you can see where the car estimates it's going to stop."
    \item[]    D3: ``Motor Manufacturers, how they would love this one because it just speaks of luxury and how clever are cars looking and create your own crossing."
\end{enumerate}

\subsubsection{Disadvantages}
\textbf{Affordability}. The cost of having the projector system and its maintenance cost could lead to affordability issues, which have not been mentioned in early studies. An eHMI solution should be cost-effective and not lead to affordability issues.

\begin{enumerate}
    \item[]    D5: ``This is quite expensive technology. So it would be probably challenging to implement."
    \item[]    D6: ``Projections are often expensive, or at least they currently are, right? So I think that's going to be a big issue as well. There's maintenance and kind of affordability and that sort of things."
\end{enumerate}

\textbf{Attention Allocation}. Road-based Projection would lead the pedestrian to pay attention to the ground in front of the AV in order to see the projected content rather than look at the AV itself. When pedestrians no longer look at the AV, that would result in them missing essential cues on the AV or the next lane. Early research on crossing intentions and eye movements has also suggested that this concept is visually effortful for pedestrians as it causes them to divide their attention between the projected content on the road surface and the car \citep{info11010013}. This disadvantage is with the concept itself (content is projected to the ground). Hence, this concept should be coupled with other concepts that do not move the pedestrian's attention away from the vehicle.

\begin{enumerate}
    \item[]    H7: ``When the projection is projected onto the road, the focus will be on the projection itself, the car which is actually that should be looked at."
    \item[]    H10: ``They weren't looking at the vehicle anymore. They were looking at the ground in front of the vehicle." 
\end{enumerate}

\textbf{Readability}. Participants discussed the issue of readability regarding seeing the projected message in the distance. Similar to Attention Allocation, we suggest this concept should be coupled with other concepts that can be noticed by pedestrians from a distance.

\begin{enumerate}
    \item[]  H12: ``If you've got like flashing red brake type lights and by flashing pulsing whatever that can be seen from a much longer way off without needing to know the detail of what it's projecting on the road."  
\end{enumerate}

\subsubsection{Concerns}
\textbf{Projector}. Several concerns have been raised around the projector, including (1) its projection quality under daylight, weather conditions, certain roads (e.g., cobbled roads), and road conditions (icy, wet, pothole); some were also reported in \citep{scalability_Mark} (e.g., environmental conditions regarding lighting, weather, time of day, and road conditions), (2) technical difficulties in projecting onto a fixed area in front and adjust the focal length while moving, and (3) technical barriers on the projector like resolution, visibility, and perception, plus the complexity of adopting the projector to the AV.

\begin{enumerate}
    \item[]    H9: ``I don't think that's gonna work on like all types of roads though, because sometimes you have like the cobbled roads and like, you know, those kinds of things."
    \item[]    D2: ``The weather conditions that would affect the light that you're it's being projected on, if it's foggy."
    \item[] D6: ``It'll work well in dark lighting, but I don't think it's gonna work very well in sunlight or if the road's gonna be wet, like it's not gonna project very well or snow? Any condition like that, it's not gonna work properly."
    \item[] D5: ``The other question is the visibility and perception of that projected images"
    \item[] D5: ``The main challenge that from technical side it will be implementation by that complex technology." 
    \item [] D5: ``The projector itself. It's quite unusual technology to adopt currently."
\end{enumerate}

\textbf{Authority and Liability}. Participants raised concerns regarding whether the AV has the authority to make its road marking. They mentioned that this could disrupt the infrastructure. In addition, they suggested that infrastructure design and crossings are in place for reasons; this concept creates a whole new crossing where the vehicle makes its crossing where it wants to be. They also raised concerns regarding the liability of specific designs, e.g., pedestrians may think it is safe to cross when the AV projected zebra crossing lines, but then the pedestrian gets hit by the AV in the next lane. In line with prior works discussing the liability of Text and Symbol concepts about the use of advice or instructions as a message for eHMIs \citep{DEY2020100174,info11010013,Liu08082020}, we agree that the AV should not have the authority to make its road marking and should not instruct pedestrians that it is safe to cross. 

\begin{enumerate}
    \item[]    H11: ``So instead of it just projecting a line if it projected the zebra crossing and you started walking across the road. And then hit by a car in the 2nd lane. Whose fault is it?"
    \item[]   H11: ``Should a vehicle have the authority to make its own road markings." 
    \item[]   D3: ``So the infrastructure design and there are certain crossings in certain places and those locations are based on there being a need for a crossing at that point to some extent in some way or another. This suddenly creates a whole new crossing exactly where I want it to be." 
\end{enumerate}

\textbf{Spatial Conflict}. The participants discussed this theme as they believe there will be information overload if every AV projects something on the road. Road-based Projection can lead to confusion at different distances; for example, when two nearby AVs project information, it could make things complex or cause conflicting movement to the same space/area. If the projection is too far away, it could confuse what and to whom it is applied. This can be resolved by including scalability aspects of eHMIs into the design consideration, where such an eHMI would work with multiple vehicles or multiple pedestrians \citep{scalability_Mark,Dey_scalable,DEWINTER2022100643}.

\begin{enumerate}
    \item[]    D3: ``If they're two vehicles nearby and they happen to project to the same space, you could get us a very complex sort of model of lines and icons and movement and whatever."
    \item[]    H11: ``A little bit worried about information overload, so we just saw it there with one car with that on it. But if every single one of these cars was projecting something on the road, there would need to be some kind of an indication to say, ok, this is the one that's actually going to stopping for me."
\end{enumerate}

\subsection{Anthropomorphic}
\subsubsection{Benefits}
Deaf people liked the idea that non-verbal communication elements such as facial expression and body language (e.g., shoulder movements) are heavily involved in sign language. Participants also argued that anthropomorphic interfaces may help build the trust and acceptance of the general public towards AVs. It attracts attention from pedestrians and is friendly. Participants from the HoH group did not discuss the perceived benefits of using this concept.

\begin{enumerate}
    \item[]   D1: ``Really fascinating concept, in sign language, we rely a lot not just on facial expression but also body language, shoulder movements, lots of different non verbal elements of communication."
    \item[]   D3: ``People love the face because again, it just speaks to you as a human."
    \item[]   D3: ``If you have human elements in technology, design that can improve trust and acceptance and things."
\end{enumerate}

\subsubsection{Disadvantages}
\textbf{Lack of Information}. Participants argued that simple anthropomorphic design/representation alone may not provide enough information related to crossing or the intention of the vehicle; it may not be a natural, intuitive piece of information for AVs coming along with this type of anthropomorphism interface. A possible solution to increase the meaning would be presenting a characterized virtual agent rather than elements of human facial expressions \citep{virtual_agent_eHMI}.

\begin{enumerate}
    \item[]   H9: ``If you didn't tell me that's a smiley face, I would have thought it was a fancy car with a fancy blue light on it."
    \item[]   H7: ``Not really indications of if I'm safe to go and it's more like just advertisement."
    \item[] H10: ``There's just not enough information there really."
    \item[] D2: ``It's not a natural intuitive piece of information for me if I was to see a driverless car coming along with a smile on its face. I didn't automatically realise that would be oh, I'm good to go."
    \item[] D5: ``The ambiguity of that symbol has already been established."
    \item[] D6: ``There's no clear insight into. Oh, now I can cross."
\end{enumerate}

\textbf{Scalability}. There is a clear scalability issue for some of the designs. The eye contact design can only deal with one pedestrian at a time as the eyes cannot see both sides separately, and it can be perceived as weird. However, the eyes cannot just look at one side when pedestrians are on both sides; this would confuse the pedestrians on the other side of the road. This issue has also been raised regarding the Tracker Light concept and has been discussed in the literature~\citep{scalability_Mark, Dey_interface, SA_issue_2,Dey_scalable}. This type of design should be avoided unless the scalability aspects have been addressed. 

\begin{enumerate}
    \item[]   D3: ``It becomes really tricky if there's more than one person, particularly because if they're on other side, so you get the strange idea."
    \item[] H10: ``What if there's a bunch of you? Who is it looking at? Is it telling like it's OK for you to cross but not OK for you?"
\end{enumerate}

\textbf{Readability}. Participants discussed the readability issue regarding seeing the Anthropomorphic interface in the distance. Similar to the Text-based interface, we suggest embedding colour with an Anthropomorphic interface to represent different driving stages (driving, yielding, stopped) or coupling this concept with other visual concepts that can be seen from a distance.

\begin{enumerate}
    \item[]   H9: ``If it's a moving car, you probably won't really see it until it's a bit closer."
\end{enumerate}

\textbf{Implementation}. Participants raised concerns that it is challenging to translate the complexities of human interaction into the AV, and that designing an anthropomorphic interface correctly is difficult. This can be addressed by employing a user-centred design approach to co-designing the interface with the end users and subsequently introducing the eHMI through a national campaign. However, attention should be paid to cultural aspects, as discussed in the following section.

\begin{enumerate}
    \item[]   D1: ``There's such a complex range of expressions and facial expressions that could be quite difficult."
    \item[]   D1: ``It would be very difficult to take the whole range, the wide range of human interactions, verbal, nonverbal and try to distil them and focus them down into one or two, three however many symbols that might replicate a human face that's a big challenge. Not sure how successful it would be."
    \item[]  D3: ``But I think there is scope in there provided it's done well, but doing anthropomorphism well with technology is really tough. It's really tough."
\end{enumerate}

\textbf{Cultural}. Participants argued that the diversity of human communication, even within one society, is complicated, and cultural nuances can pose a danger. This has also been discussed in \citep{DEY2020100174}. Cross-nations or cross-cultural studies must be conducted to ensure the eHMI is inclusive; a national campaign for eHMI education must be in place to ensure everything is clear.

\begin{enumerate}
    \item[]   D1: ``The UK is a very diverse society that we have people from different countries and different cultures. And so the diversity of human communication even within one culture. When you think about across multiple cultures, how people communicate verbally non verbally as well, it's so complicated."
    \item[] D1: ``When you think about across multiple cultures, how people communicate verbally non-verbally, it's so complicated. So trying to translate that into something as simple as a smile or a single symbol on a car, I think will be very challenging."
    \item[]   D6: ``I think there's cultural nuances there as well, just because I smile at something doesn't mean they can cross the road."
\end{enumerate}

\subsubsection{Concerns}
\textbf{Perception}. Participants raised perception concerns about using an anthropomorphic interface on the AV. It would be difficult for people to take it seriously if it has a childish style, and Pedestrians may also mistake the anthropomorphic interface for a new vehicle brand or logo, depending on the location of the eHMI.

\begin{enumerate}
    \item[]  H7: ``It might just be like a logo of the car company."
    \item[]  H8: ``The new car manufacturer Smiley."
    \item[]  H7: ``It just reminded me of Amazon."
    \item[] H10: ``One of the problems that I had, I thought an awful lot of it looked really childish, and that makes it difficult to take seriously."
\end{enumerate}

\textbf{Ethical}. The intention of having an anthropomorphic interface was to make eHMI friendly to the pedestrian. However, participants raised concerns about having an AV hit a pedestrian with a smiling face in an AV-pedestrian incident. As the research and design of eHMI have predominantly focused on cases with no incidents, it needs to be clarified how eHMI displays should function after such AV-pedestrian incidents. In addition, participants discussed the uncanny valley effect of this concept.

There should be a status of eHMI (hazard) that has a similar purpose to hazard lights being turned on during an AV incident or simply turning off eHMI and turning on the hazard lights. Further work is needed to (1) consider the eHMI content in an AV-human incident and (2) explore the consequences of a potential interface during such an incident. 

\begin{enumerate}
    \item[] H12: ``If they get hit by a smiling car."
    \item[] H10: ``If you're lying on the ground and this thing is smiling at you, would you think it was being sarcastic or something."
    \item[] H12: ``An interesting question in there about how the different kinds of displays impact on the consequences."
    \item[] D3: ``But they need to be designed and managed very, very well and very, very carefully. It's very easy also to get into what we refer to as the uncanny valley."
\end{enumerate}

\section{Limitations and Future Work}
This study employed an exploratory qualitative approach to understand the perceived accessibility of six visual eHMI concepts. Although the inclusion of DHH people and stakeholders from different professional backgrounds enabled the consideration of diverse perspectives, the relatively small sample and the heterogeneity of participants' hearing characteristics limit the transferability of our findings to the wider DHH population. Furthermore, the mixed composition of the focus groups may have influenced the nature of the discussions, and differences between the two groups should not be interpreted as systematic differences between deaf and hard-of-hearing pedestrians.

Participants discussed eHMI concepts through images and video demonstrations rather than interacting with them during actual or simulated road crossing activities. Consequently, the findings reflect perceived benefits, barriers, and concerns rather than observed crossing behaviour, communication effectiveness, or safety outcomes. The perceptions reported may also have been influenced by the specific implementations presented rather than the broader eHMI design categories they represented.

\section{Conclusion}
Limited research has investigated the accessibility of eHMIs for DHH pedestrians. Through a multidisciplinary focus group study involving six DHH participants and six relevant stakeholders, we explored existing road-crossing challenges and the perceived accessibility of six commonly investigated visual eHMI concepts. Among these concepts, Brake Light, Text, and Symbol emerged as promising visual eHMI concepts, based on the qualitative feedback presented in this paper and the quantitative rankings previously reported in \citet{10.1145/3772318.3790738}. In addition, we also (1) produced a general list of user needs for all eHMIs (such as eHMI education, standardisation and regulation, accessibility and inclusion) and (2) summarised user thoughts for each eHMI concept. Our results, in line with prior research, suggest that the eHMIs are necessary and reasonable.

\begin{acks}
The authors would like to thank all participants for their contributions to this study. This work was supported by the Royal Society under Grant No. RG$\backslash$R1$\backslash$241114. This work formed the foundation for subsequent research on inclusive eHMIs by the author team \citep{xu2027haptic,10.1145/3772318.3790738,10.1145/3772318.3791557,xu2027sendaudio}.

\end{acks}

\bibliographystyle{ACM-Reference-Format}
\bibliography{main}

\appendix

\end{document}